\documentclass[10pt,leqno,twoside]{article}
\usepackage[T1]{fontenc}
\usepackage[utf8]{inputenc}
\usepackage[paperwidth=7.6in,paperheight=10.35in,textwidth=6.16in,
  top=.81in,bottom=.74in,headheight=15pt,headsep=16pt,footskip=26pt,
  hcentering]{geometry}
\usepackage{amsmath,amsthm}
\usepackage[scaled=.975]{scholax}
\usepackage[nc]{newtxmath}
\usepackage{microtype,booktabs,array,graphicx,tikz,xcolor,caption,fancyhdr,titlesec,needspace}
\usetikzlibrary{arrows.meta,positioning}
\usepackage[authoryear,round]{natbib}
\setcitestyle{aysep={ },citesep={; }}
\usepackage[bookmarksopen=true,bookmarksnumbered=true,hidelinks,
  pdftitle={Revealed history in Andean quipus and the design of memory},
  pdfauthor={Victor H. Aguiar}]{hyperref}

\renewcommand{\thesection}{\Roman{section}}
\renewcommand{\thesubsection}{\thesection.\Alph{subsection}}
\titleformat{\section}{\centering\normalsize\scshape}{\thesection.}{.5em}{}
\titlespacing*{\section}{0pt}{10pt plus 2pt}{7pt}
\titleformat{\subsection}{\normalsize\itshape}{\thesubsection.}{.5em}{}
\titlespacing*{\subsection}{0pt}{8pt plus 1pt}{4pt}
\titleformat{\subsubsection}{\normalsize\itshape}{}{0pt}{}
\titlespacing*{\subsubsection}{0pt}{6pt plus 1pt}{3pt}
\AtBeginDocument{\setlength{\abovedisplayskip}{6pt}
  \setlength{\belowdisplayskip}{6pt}\setlength{\abovedisplayshortskip}{3pt}
  \setlength{\belowdisplayshortskip}{4pt}}
\newcommand{\notehead}[2]{\Needspace{9\baselineskip}%
  \pdfbookmark[2]{Note #1. #2}{note#1}\section*{Note #1. #2}}
\newcommand{\unit}[1]{\subsubsection*{#1}}
\newcommand{\sub}[1]{\par\smallskip\noindent\emph{#1.}\enspace}
\newcommand{\result}[2]{\par\medskip\noindent\textsc{#1} (#2).\enspace}
\newcommand{\source}[2]{\href{#1}{#2}}
\newcommand{\doi}[2]{\href{https://doi.org/#1}{#2}}

\definecolor{sea}{HTML}{006761}
\definecolor{iron}{HTML}{202D35}
\definecolor{clay}{HTML}{A34125}
\definecolor{pale}{HTML}{CEDCDB}
\definecolor{shade}{HTML}{475B61}
\newcommand{\rope}[2]{\draw[iron,line width=2.3pt,line cap=round] #1--#2;
  \draw[white,line width=.4pt,densely dashed] #1--#2;}
\newcommand{\knot}[2]{\draw[#2,line width=1pt,fill=white] #1 ellipse (.086 and .056);}
\newcommand{\figlabel}[1]{\textit{#1}}

\newcommand{\plate}[2]{\caption{#1}\par\nobreak\vspace{2pt}%
  {\footnotesize\raggedright\noindent #2\par}}
\newenvironment{evidencetable}[1]{%
  \par\addvspace{6pt}\noindent\begin{minipage}{\linewidth}
  \centering\small\captionof{table}{#1}%
}{\end{minipage}\par\addvspace{6pt}}
\newcommand{\ftr}[1]{\source{https://khipus.up.edu.pe/archivo-radicati/ftr-#1/}{FTR-#1}}
\begin{document}
\thispagestyle{empty}
\pdfbookmark[1]{Revealed history}{start}
\begingroup
\renewcommand{\thefootnote}{\fnsymbol{footnote}}
\begin{center}
{\fontsize{14}{17}\selectfont REVEALED HISTORY IN ANDEAN QUIPUS\\
AND THE DESIGN OF MEMORY\footnotemark\par}
\vspace{8pt}
{\large\scshape Victor H. Aguiar\par}
\end{center}
\footnotetext{Department of Economics, Simon Fraser University, Burnaby, Canada.
\href{mailto:vaguiarl@sfu.ca}{vaguiarl@sfu.ca}. Working paper, 14 December 2026.
The mathematical chapter begins on p.~\pageref{math-start} and the supplementary
notes on p.~\pageref{notes}.}
\endgroup
\vspace{3pt}
{\small\noindent
A handwritten inventory of an Andean quipu lists 53 hanging cords. The modern catalogue lists 54. Can we still tell which cord each row describes?
I introduce the Neo Quipu, a mathematical way to record what was observed, where it was observed and which conclusions depend on it. I show how to find the observations that must survive to preserve an answer, and what two records must tell each other to answer a new question.
For the unequal inventories, I allow one omitted cord, any starting point, either direction and at most one disagreement in the number of attached branches. Four alignments fit. They agree on the identity of 50 cords. All four disagree with the inventory on the same row, yet deleting that row makes the reconstruction less precise. Two reliable identity checks, chosen in sequence, could distinguish the four alignments. Choosing the checks in advance requires three.
I apply the method to six Santa Valley quipus and to the Puruchuco accounts. A matching example turns the question around: what should we ask today so we can still make a decision after someone leaves?

\par}
\section{A Number Needs an Address}
Imagine laying Carlos Radicati's handwritten list next to the quipu he described in Peru's Santa Valley. The first row seems to belong to the first cord, the second to the second. But if the list skips one cord, every later row points to the wrong place. The knots can give us the right number and we can still put it in the wrong account.
\par
\begin{figure}[!ht]
\centering
\begin{minipage}[c]{.46\linewidth}
\includegraphics[width=\linewidth]{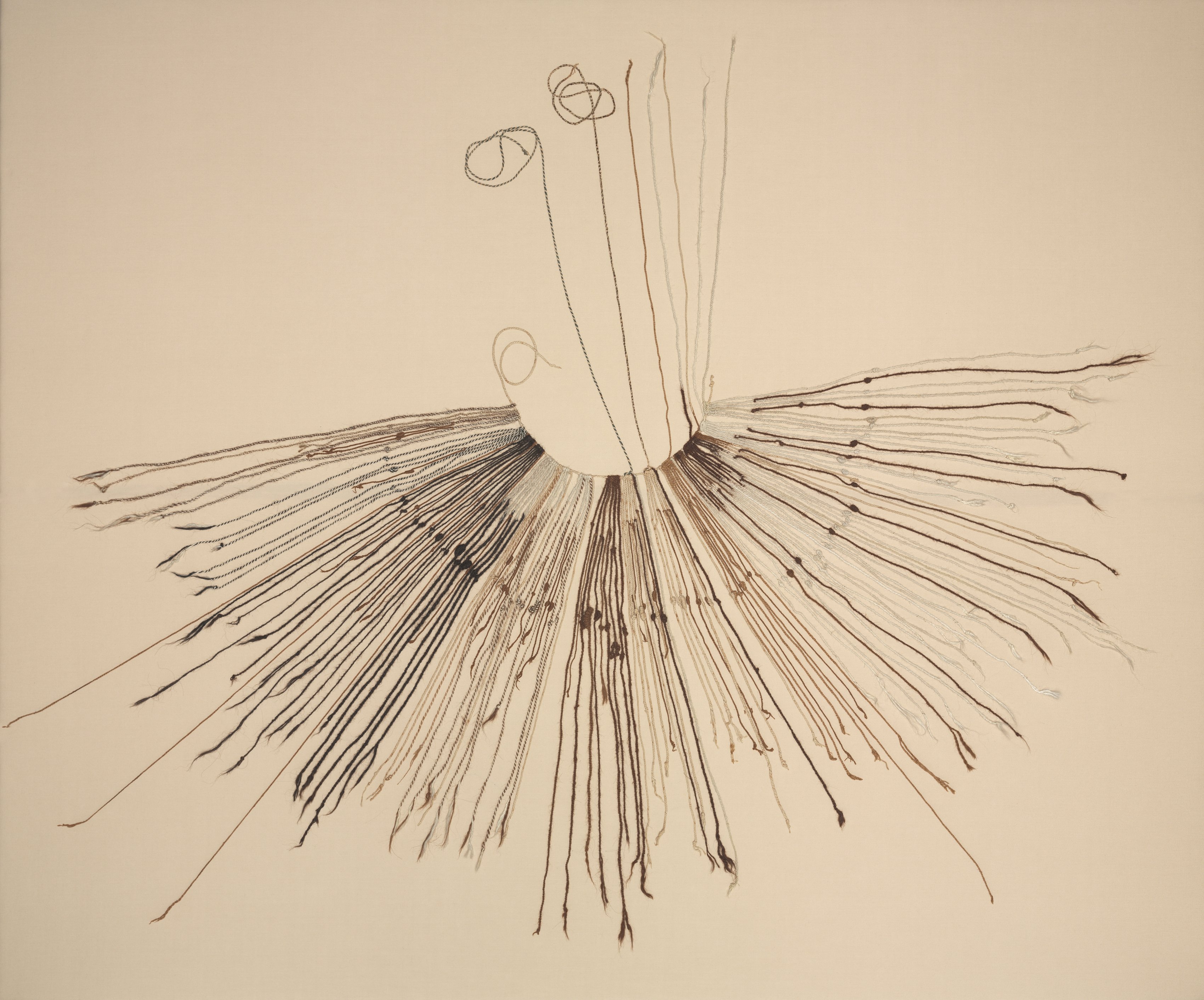}
\end{minipage}\hfill
\begin{minipage}[c]{.52\linewidth}
\centering
\begin{tikzpicture}[x=1cm,y=.9cm,font=\sffamily\small]
\rope{(0,0)}{(6.7,0)}
\draw[line width=1.45pt,clay] (.75,0) ..controls (.64,-1.1) and (1.07,-2.2)..(.73,-4.2);
\draw[line width=1.25pt,sea] (.76,-.85) ..controls (1.65,-1.1) and (2.0,-1.25)..(2,-2.1)--(2,-4.05);
\knot{(.76,-.85)}{sea}
\knot{(2,-2.15)}{sea}
\knot{(2,-3.11)}{sea}
\knot{(2,-3.25)}{sea}
\node[below left,iron] at (6.7,-.02){Primary cord};
\node[right,clay] at (.88,-.41){Pendant 13};
\node[right,sea] at (2.18,-1.31){First subsidiary};
\node[right,align=left] at (2.18,-2.15){Single knot: one ten};
\node[right,align=left] at (2.18,-3.17){Long knot: two units};
\node[right,sea] at (2.18,-4){\bfseries Address 13.1\quad Value 12};
\end{tikzpicture}
\end{minipage}
\plate{A Branch Gives a Number Its Address}{Left, Inka quipu, Cleveland Museum of Art, gift of John Wise, 1940.469 (CC0). Right, a selected branch drawn from Thompson's catalogue entry KT005 for the same object. The drawing encodes attachment and decimal place; it does not locate this branch in the photograph. Colours distinguish roles, not fibres.}
\label{fig:object}
\end{figure}

Look at the branch in Figure~\ref{fig:object}. It hangs from the thirteenth pendant, or hanging cord, of a quipu in Cleveland. One knot records a ten and a second records two units. The value is twelve. Its address is 13.1: the first branch on pendant 13.

Why keep both? Two sets of entries on the same object add to twelve: $2+1+9$ and $10+1+1$ (Note 5). If we know which three entries belong together, covering the nine gives a small arithmetic problem: $12-2-1=9$. If all we know is the total, we cannot tell which entries to use.

Andean accounts often carry overlapping information \citep{archives,science,thompson}. It can help us recover a missing entry. But a second account may copy the first, and a correspondence chosen to make totals agree cannot then serve as an independent test of the totals.

\unit{What the evidence settles}

I call the question \emph{revealed history}: what do all the reconstructions consistent with the surviving evidence have in common? As in partial identification \citep{tamer}, we can answer one question without settling every other one. If two plausible reconstructions point to different cords, the task is to find an observation on which their predictions differ.

The \emph{Neo Quipu} is the mathematical record I use for this task. It keeps each observation together with its address and its source. A reader can follow those connections in either direction. Starting from a missing row, ask which conclusions are at risk. Starting from a conclusion, ask which rows must be kept. The \hyperref[math-start]{mathematical chapter} gives the rules for doing both and for joining records.

\unit{Two ways to use a second record}

First, suppose we have already read both records. At Puruchuco, two quipus have five corresponding blocks. Hide the correspondence. Matching by colour alone leaves 72 of 120 orders tied and excludes the documented one. Instead, use colour to locate the white cords. Four distinct numbers on them pair four blocks; the fifth follows by elimination. All ten other entries that can be checked agree (Note 5). This is a reconstruction from known records.

Now suppose we must choose where to look \emph{before} reading the second record. Consider two rival alignments. If one count may be wrong, two differing positions are not enough: a report could take one count from each rival. Three differing positions suffice. In general we need more than twice as many differences as permitted errors, but only between reconstructions that give different answers to our question \citep{test,hamming}.

The difference between these two tasks matters at Santa Valley. Our original test assumed that the handwritten list and the catalogue had the same length. On quipu No.~1 that test failed before we could score it. What could we still learn from the two inventories?

\section{The Disagreement Worth Preserving}

Take the 53 rows in Radicati's inventory of Santa Valley No.~1. In the modern catalogue, set aside one of the 54 pendants. Start at any of the remaining 53 and read in either direction. That gives $54\times53\times2=5{,}724$ ways to pair the rows with cords. Compare the number of branches attached directly to each cord. No pairing fits perfectly. Allow one disagreement and just four remain. All start at pendant 1 and go forwards. The closest reversed order differs at 16 rows.

\begin{figure}[!ht]
\centering
\begin{tikzpicture}[x=1cm,y=1cm,font=\sffamily\small]
\node[anchor=west] at (0,.45){\bfseries (a)\quad Four maps, one local reading};
\node[anchor=west] at (7.45,.45){\bfseries (b)\quad Where the maps disagree};
\node[anchor=west,text=shade,font=\sffamily\footnotesize] at (.08,-.06){Catalogue pendant};
\node[anchor=west,text=shade,font=\sffamily\footnotesize] at (.08,-3.28){Handwritten row};
\rope{(.25,-.72)}{(6.63,-.72)}
\rope{(.25,-2.52)}{(6.63,-2.52)}
\foreach \a in {0,...,5}{
  \pgfmathsetmacro{\x}{.62+1.13*\a}
  \node at (\x,-.44){\the\numexpr\a+4\relax};
  \draw[iron,line width=1pt] (\x,-.72)--(\x,-1.1);
  \knot{(\x,-1.1)}{iron}
}
\foreach \a in {0,...,4}{
  \pgfmathsetmacro{\x}{.62+1.4125*\a}
  \node at (\x,-2.86){\the\numexpr\a+4\relax};
  \draw[iron,line width=1pt] (\x,-2.52)--(\x,-2.15);
  \knot{(\x,-2.15)}{iron}
  \ifnum\a=0
    \draw[sea,very thick] (\x,-1.17)--(\x,-2.08);
  \else\ifnum\a=4
    \draw[sea,very thick] (\x,-1.17)--(\x,-2.08);
  \else
    \draw[clay,thick,dashed] (.62+1.13*\a,-1.17)--(\x,-2.08)--(1.75+1.13*\a,-1.17);
  \fi\fi
}
\draw[pale,line width=.7pt] (7.12,.63)--(7.12,-3.13);
\node[anchor=west,text=shade] at (7.55,-.13){Row};
\foreach \col/\num in {0/2,1/4,2/8,3/14,4/23}
  \node[text=shade] at (11+.98*\col,-.13){\num};
\draw[pale] (7.65,-.41)--(15.35,-.41);
\foreach \row/\titletext/\values in
 {0/{Sheet}/{2,1,2,3,1},1/{Omit 5--8$^*$}/{2,1,2,3,0},2/{Omit 4}/{2,0,2,3,0},3/{Omit 9}/{2,1,0,3,0}}{
 \pgfmathsetmacro{\y}{-.78-.65*\row}
 \node[anchor=west] at (7.55,\y){\titletext};
 \foreach \val [count=\col from 0] in \values{
  \ifnum\val=0
    \node[circle,fill=clay,text=white,inner sep=2pt] at (11+.98*\col,\y){0};
  \else
    \node at (11+.98*\col,\y){\val};
  \fi
 }}
\end{tikzpicture}
\plate{Recovering Addresses without Guessing the Missing Pendant}{
\figlabel{(a)} Solid threads connect the same addresses on all surviving maps. Dashed threads mark alternatives, not physical ties. Each valid map skips one of the four unbranched pendants, preserving order. \figlabel{(b)} Counts on one smallest set of rows. Rust marks a discrepancy. $^*$Omitting any \emph{one} of pendants 5 through 8 gives the same counts.}
\label{fig:absence}
\end{figure}

\unit{What the four maps share}

Handwritten rows 1--4 match their own numbers. Rows 8--53 match the next higher catalogue number. This locates 50 of 53 entries. For the remaining three rows each address can shift by one place (Figure~\ref{fig:absence}(a)). All four candidate omissions fall in a run of identical counts. Even a perfect recount of these same values cannot distinguish the omissions.

\unit{Why keep row 23?}

Radicati lists a branch at row 23. Its counterpart, catalogue pendant 24, has none. Consider omitting pendant 4 instead. That map disagrees only at rows 4 and 23. Erase either row and it fits the one-discrepancy allowance. Omitting pendant 9 makes the same argument for rows 8 and 23. The disagreement at 23 therefore helps locate a different omission, far away on the cord.

We asked which rows a second reader would need to keep to reproduce the four possibilities. There are 45 smallest sets of five rows. Every set must include 4, 8 and 23. No fourth row alone rules out the remaining rivals. Rows 2 and 14 together do (Figure~\ref{fig:absence}(b)). These five rows were selected \emph{after} reading the sheet. They preserve the conclusion of that reading; they do not replace the original test.

\unit{What would resolve the tie?}

Two discrepancies admit seven maps. With one, the four surviving maps call for a different observation: a reliable link from handwritten row 7 to catalogue pendant 7 would select omission 8. A link to pendant 8 would exclude it.

First trace row 6. If it corresponds to pendant 7, the omission was 5 or 6: trace row 5. If it corresponds to pendant 6, the omission was 7 or 8: trace row 7. Without the first answer, a reader must request all three traces. These are proposed checks of identity, not further counts (Note 11).

\section{What to Inspect before Seeing the Answer}

The result for No.~1 used both inventories. To see how we selected observations in advance, we return to the full collection. We paired the six museum numbers in the Open Khipu Repository with Radicati's records in Lima. Earlier work asked whether these objects correspond to a colonial census \citep{medrano,fitz}. Here we ask whether the same cords can be recognized in two inventories, allowing any starting point and either direction.

\unit{When colour fails}

On No.~6, the locations at which colour changes along a pendant form a distinctive pattern. Radicati groups 288 pendants into 48 series. His description of which series change colour agrees with all 287 positions for which the modern database records a colour. Only one of the 576 starts and directions achieves this agreement. For the remaining position, 76, the other five members of its series suggested two sections with a change near one quarter of the length. The handwritten entry records 10 and 28~cm. The fraction agrees even though the total differs from the modern 31~cm (Supplementary Note 2).

On No.~5 the same feature has no power: every ordinary pendant has one recorded colour span. We instead distinguished single from mixed colours within a cord. In the modern data, single colours at positions 13, 91 and 186 together identify just one of 408 placements. No pair does. We saved that prediction before consulting the colour charts. Both charts label the series containing 186 as mixed. The result leaves 55 placements, excluding the written one.

\unit{An alternative in the branches}

Counting direct subsidiaries gives a stronger comparison on this object. In written order the records disagree at four of 204 addresses. Even the next closest alignment disagrees at 52. Of 65 pendants assigned a subsidiary by either record, 61 have the same positive count in both. With the two section markers fixed, only a forward and a reflected placement remain. At pendants 2, 3 and 4 they predict counts of $(1,2,1)$ and $(0,1,2)$. The chart gives $(1,2,1)$. We selected this illustration after comparing the records.

The four disagreements are informative. Next to 14, Radicati's draft notes a mark suggesting a former attachment. At 190, the note describes a trace. The summary counts both. The other two differences concern neighbouring pendants 55 and 56. The individual sheets and the modern record place a branch at 55; the summary assigns one to 56. Radicati also writes that no series begins with a subsidiary. Pendant 55 begins a series. The disagreement changes the truth of that statement in the records, and identifies the attachment to inspect on the object.

\unit{Why look for branches elsewhere?}

In this case any two placements of the modern branch sequence differ in at least 54 entries. Thus 26 arbitrary count errors still leave the original placement closer than any rival. The corresponding separation for mixed colours is only 16. These are properties of the recorded sequences. The next test asks whether this advantage can be useful without counting every branch.

\section{Five Places to Look}

For the remaining four objects we fixed the rule, positions and branch counts before consulting the individual tables. On the catalogue sequences of Nos.~1, 2 and 3, five counts distinguish the written order even with one error. Every four-position set fails against a rival. This test requires the two inventories to have the same number of rows.

On Nos.~2 and 3, all ten selected counts matched the earlier records (Figure~\ref{fig:panels}). Choosing where to look matters. Only 609 of 43,949,268 five-address sets on No.~2 and 817 of 111,469,176 on No.~3 give the one-error guarantee.

On No.~4 a reflection fixes the sole branching pendant in the catalogue. Radicati lists an additional zero-length entry. Allowing one count discrepancy leaves four placements. Three lengths selected before reading a companion table agreed with the written order within 2~cm. None agreed with a rival. Two lengths cannot guarantee this distinction if one can be arbitrarily wrong (Supplementary Note 9).

\begin{figure}[!ht]
\centering
\begin{tikzpicture}[x=1cm,y=1cm,font=\sffamily\small]
\node[anchor=west] at (-.1,.55) {\bfseries (a)\quad Five reads on No. 2};
\node[anchor=west] at (7.65,.55) {\bfseries (b)\quad Five reads on No. 3};
\foreach \offset/\sites in {0/{2/1,3/2,20/1,32/2,33/3},7.75/{2/0,9/2,27/2,48/1,89/1}}{
\begin{scope}[shift={(\offset,0)}]
\rope{(0,-.23)}{(7.15,-.23)}
\foreach \pos/\n [count=\i from 0] in \sites{
 \pgfmathsetmacro{\x}{.54+1.43*\i}
 \node at (\x,.045){\pos};
 \draw[clay,line width=1.2pt] (\x,-.23)--(\x,-1.76);
 \foreach \j in {1,2,3}{
   \ifnum\j>\n\relax\else
   \pgfmathsetmacro{\y}{-.21-.33*\j}
   \draw[sea,thick](\x,\y)--(\x+.39,\y-.18)--(\x+.39,\y-.5);
   \knot{(\x,\y)}{sea}
   \fi}
 \node[sea,font=\bfseries\sffamily] at (\x,-2.04){\n};
}
\end{scope}}
\node[anchor=west] at (-.1,-2.7) {\bfseries (c)\quad No. 1: candidate catalogue address with no corresponding row};
\foreach \y/\textlabel in {3.25/Branch counts alone,3.85/Add the group description,4.45/Add the broken-stub rule}{
\node[anchor=west] at (0,-\y) {\textlabel};}
\foreach \x/\i in {7.6/5,9.3/6,11/7,12.7/8}{
 \foreach \z in {3.25,3.85,4.45}{
  \draw[pale] (\x,-\z) circle (.21);}
 \node[fill=sea,circle,inner sep=2.2pt,text=white] at (\x,-3.25){\i};
 \ifnum\i>6 \node[fill=sea,circle,inner sep=2.2pt,text=white] at (\x,-3.85){\i};\fi
 \ifnum\i=8 \node[fill=clay,circle,inner sep=2.2pt,text=white] at (\x,-4.45){\i};\fi
}
\end{tikzpicture}
\plate{What Five Inspections Can Establish}{\figlabel{(a), (b)} Numbers above the support give selected catalogue positions; numbers below give direct subsidiary counts in both records. Horizontal distances are compressed. \figlabel{(c)} Filled circles retain candidates for the unmatched address under successive assumptions. The third row assumes the earlier inventory omitted a broken stub.}
\label{fig:panels}
\end{figure}

\unit{Can the grouping resolve the missing cord?}

The unequal lengths on No.~1 ruled out the original test. Our later reconstruction left four possible omissions (Figure~\ref{fig:absence}). Radicati recorded one more clue: the sizes of the groups.

Only the second of Radicati's nine groups has five pendants instead of six. Under a six-place grouping that leaves 7 and 8. The catalogue lists a 42.5-cm pendant at 7 and a zero-length broken end at 8. If the earlier count omitted a stub, it was 8. The discrepancy alone does not establish physical loss.

\unit{What the disagreements record}

Across the four tables, each alignment left one extra subsidiary entry in Radicati's record. Three marginal notes describe traces; the fourth describes a branch broken at $2\frac12$~cm. For No.~2 we predicted the reference to a trace at 46 before consulting its companion table. The record of an attachment can outlast the cord.

\section{How Few Colours Locate Two Gaps?}

At Puruchuco, the problem is harder. The order is fixed but two addresses are missing from the shorter of two inventories. We compared 58 surviving body cords on UR064 with a proposed frame of 60 on UR068, after an introduction of 13 positions \citep{puruchuco}. There are 1,770 ways to place two gaps. We withheld knot amounts from the calculation.

If we transfer the allowed positions of each colour within a four-place cycle from the longer object, three readings survive. All skip position 37; the other gap is at 59, 60 or 61. This yields a partial reconstruction and a reason to seek new evidence. For example, an independent correspondence placing the shorter record's cord 59 opposite the longer record's 60 would select the last reading.

A different rule uses only the shorter inventory. Suppose each recurring colour code always occupies the same place in the four-position cycle. Two colours may share a place. This rule selects gaps 37 and 61. After seeing the pattern, we found that seven of the 58 readings suffice to force this answer and six cannot (Figure~\ref{fig:gaps}).

\begin{figure}[!ht]
\centering
\begin{tikzpicture}[x=1cm,y=.9cm,font=\sffamily\small]
\rope{(0,0)}{(14.55,0)}
\foreach \x/\name/\code/\tone in {.65/34/W/sea,2.5/36/GG/clay,4.35/37/W/sea,6.2/43/GG/clay,9.15/59/GG:AB:W/iron,11.5/60/W/sea,13.75/66/GG:AB:W/iron}{
\node[above] at (\x,.1){\name};
\draw[\tone, line width=1.5pt] (\x,0)--(\x,-.69);
\node[below,text=\tone,font=\sffamily\footnotesize\bfseries] at (\x,-.7){\code};}
\foreach \x/\z/\colorname/\depth in {.65/4.35/sea/1.42,2.5/6.2/clay/1.85,4.35/11.5/sea/2.3,9.15/13.75/iron/1.42}{
\draw[\colorname,thick] (\x,-\depth+.18)--(\x,-\depth)--(\z,-\depth)--(\z,-\depth+.18);}
\foreach \x/\addr in {3.425/37,10.325/61}{
\draw[clay,dashed] (\x,.42)--(\x,-2.55);
\node[below,clay] at (\x,-2.55){Reference gap \addr};}
\end{tikzpicture}
\plate{Four Repetitions Locate Two Unmatched Positions}{The upper numbers label surviving cords on UR064. Brackets connect identical catalogue codes. Each bracket spans one missing position under the four-place rule. The dashed lines refer to the longer frame, so its address 37 lies before the shorter record's cord 37. Display spacing is schematic.}
\label{fig:gaps}
\end{figure}

Two occurrences of the same colour must be a multiple of four steps apart in the completed inventory. Each bracket spans a distance one short of such a multiple. Each must therefore cross one gap. The disjoint spans from 34 to 37 and from 59 to 66 already account for both. Overlapping brackets then locate the first gap just after cord 36 and the second just after cord 59.

The lower bound is as revealing as the reconstruction. Moving a gap one position changes the address of just one survivor. A decisive set must include the four neighbours of the two gaps. Two of those colours each require a second occurrence. With six observations the other two neighbours could still move together undetected; a seventh breaks the tie. Lean verifies sufficiency and minimality under the stated rule. Masking pairs of known positions in the longer object gave a unique correct placement in 1,435 of 1,770 cases; 335 remained tied. These are overlapping checks on one inventory. The existence of two physically lost cords remains an open material question.

\unit{What would settle the reading?}

The two colour rules ask different things of the evidence. The first permits a colour to occupy any role it occupies on the other object. The second requires internal consistency on this object alone. An independent tracing of cords 58 and 59 can distinguish all three surviving maps. If both correspond to 60 and 61 respectively, the seven-cord reconstruction is wrong despite its exact internal fit.

\section{Designing a Record for Tomorrow}

An archivist inherits a record. A designer can still decide what goes into it. Suppose two studios, Art and Film, each have one place. Dina wins Art. If she leaves tomorrow, can both studios fill their places without calling anyone back?

This example draws on the separate paper on limited-attention deferred acceptance (LA-DA) by \citet{attention}. In classical deferred acceptance \citep{gale}, a proposer approaches the best remaining option. When attention is limited, a proposal need only identify the best option considered. An earlier rejection can also matter again if the offer that justified it disappears. Here we hold permission to match fixed and isolate one question: what must the studios learn about their own rankings?

\begin{figure}[!ht]
\centering
\begin{tikzpicture}[x=1cm,y=1cm,font=\sffamily\small]
\rope{(0,0)}{(14.55,0)}
\foreach \x/\who/\a/\b/\c/\d in {.32/Art/Leo/Sam/Dina/Leo,8.15/Film/Noor/Iris/Leo/Noor}{
\node[above right,font=\sffamily\bfseries] at (\x,.06){\who};
\draw[clay,line width=1.4pt] (\x,0)--(\x,-1.65);
\knot{(\x,-.52)}{sea}
\knot{(\x,-1.18)}{sea}
\node[right] at (\x+.14,-.52){1\quad \a\ ahead of \b};
\node[right] at (\x+.14,-1.18){2\quad \c\ ahead of \d};
\node[right,text=sea] at (\x,-2.05){Before: \textbf{\c}};
\node[right,text=sea] at (\x,-2.60){After: \textbf{\d}};}
\draw[sea,thick,-{Stealth}] (4.4,-1.66) .. controls (5,-2.85) and (7,-2.85) ..(7.98,-1.4);
\node[align=center,sea,font=\footnotesize\sffamily] at (6.13,-.74){Does Leo\\reach Film?};
\end{tikzpicture}
\plate{A Market Record for Two Dates}{Each pendant stores the two comparisons asked at one place on the illustrated preference profile. The answer passed from Art to Film changes from yes to no after Dina leaves. Both places use the comparisons already stored.}
\label{fig:market}
\end{figure}

Dina and Sam want only Art. Noor and Iris want only Film. Leo prefers Art but would accept Film. The studios have fixed strict rankings and answer pairwise questions truthfully. They may compare any eligible candidates in advance.

Ask Art whether Dina beats Leo, then whether Dina beats Sam. If Dina wins twice, we know who gets Art today. We still have no idea whether Leo or Sam should replace her.

Change just the order. Ask Art to compare Leo with Sam first, then compare the winner with Dina. In Figure~\ref{fig:market}, Leo beats Sam and Dina beats Leo. Art now knows both winners at the same cost. Film compares Noor with Iris, then the winner with Leo. When Dina leaves, Leo moves from Film to Art and Noor takes Film. All Film needs to hear from Art is whether Leo is still looking.

For a chain of $L$ places with the same structure, the worst case requires two questions per place today. Asked in the right order, those same $2L$ questions also settle the chain after the specified first departure. The identity of the possible departures matters. At a single place with three candidates, preparing for either of two named candidates to leave requires three questions (Note 7).

The archive and the market pose the same question at opposite ends of a record's life. In one, the reader asks which missing observation would settle a dispute. In the other, a designer can preserve that observation before it disappears. To write for a future absence, start with two histories that would demand different answers, and record where they differ.

\clearpage
\section{The Mathematics of the Neo Quipu}
\label{math-start}
Two records tell us that Film is Dina's first choice. Film closes. Can we tell whether she would choose Art or Jazz? To see why the records can give different answers, read the knots in Figure~\ref{fig:splicing}. Here the studios are options and Dina is the person comparing them. This example starts afresh; it uses no assumptions about the preceding market.

\subsection{Knots, Addresses, and Readings}

Each cord names an option. A J on the Art cord means Dina chose Art over Jazz. An A on Film means she chose Film over Art. The chain lets us infer that she prefers Film to Jazz. In the fork she compared both options with Film but never compared them with each other. The fork cannot tell us what she would do if Film closed.

Write $x\to y$ for a knot named $x$ on the cord of $y$. The arrow goes from the less preferred to the more preferred option. We can follow a path of arrows when they describe the same person's fixed strict ranking. We cannot combine one person's choice with another's as if they were one ranking.
\begin{figure}[!ht]
\centering
\begin{tikzpicture}[x=1cm,y=1cm,font=\sffamily\small]
\foreach \x/\heading in {0/Chain,5.25/Fork,10.5/Hide Art in the chain}{
  \begin{scope}[shift={(\x,0)}]
    \node[above,iron,font=\sffamily\bfseries\small] at (2,0.16) {\heading};
    \rope{(0,0)}{(4,0)}
    \foreach \u/\key/\col in {0.55/Jazz/clay,2/Art/sea,3.45/Film/iron}{
      \ifdim\x pt>9pt
        \ifdim\u pt=2pt
          \draw[pale,dashed] (\u,0)--(\u,-1.65);
          \node[below,text=shade] at (\u,-1.65){hidden};
        \else
          \draw[\col,line width=1.15pt] (\u,0)--(\u,-1.65);
          \node[below,\col] at (\u,-1.65){\key};
        \fi
      \else
        \draw[\col,line width=1.15pt] (\u,0)--(\u,-1.65);
        \node[below,\col] at (\u,-1.65){\key};
      \fi
    }
  \end{scope}}
\foreach \x/\y/\name/\col in {2/-.63/J/clay,3.45/-1.15/A/sea,8.7/-.63/J/clay,8.7/-1.15/A/sea}{
  \node[draw=\col,fill=white,text=\col,very thick,circle,inner sep=1.9pt,font=\sffamily\bfseries\footnotesize] at (\x,\y){\name};}
\node[draw=clay,dashed,fill=white,text=clay,very thick,circle,inner sep=1.9pt,font=\sffamily\bfseries\footnotesize] at (13.95,-.86){J};
\end{tikzpicture}
\plate{The Same Winner, Different Memories}{Both records put Film first. Only the chain tells us what to choose if Film closes. If Art instead leaves, the dashed J preserves the chain's implication that Film beats Jazz. Letters and colours name the compared alternatives. Vertical distance has no meaning.}
\label{fig:splicing}
\end{figure}

\result{Proposition 1}{hiding a name}Before hiding a name $k$, add $x\to y$ for every $x\to k\to y$, marking these knots as derived. Then remove $k$ and its incident knots. For any list of names to hide, the final reachability relation on the remaining names is the original one restricted to them, regardless of order.

\begin{proof}
Expand each new arrow to its old two-step path. Conversely, any old path between surviving names can bypass $k$ by its new arrow. Repeat for each name. Thus we keep every implication about the remaining names, even though the drawings may differ.\end{proof}

\unit{From a drawing to a record}

I call this modern construction, inspired by Andean quipus, the \emph{Neo Quipu}. Write
\begin{equation}
 Q=(F,X,(D_x)_{x\in X},C,B).
\end{equation}
The ordered forest $F$ tells us where things attach: 13.1 is the first branch of pendant 13. The names in $X$ identify the facts we track. A reading's name includes its source and address; $D_x$ lists its possible values. The constraints $C$ separate what we observed from the rules we impose. The \emph{boundary} $B\subseteq X$ lists what another record may need.

A \emph{history} is one way of filling in all the values consistently. A question $t$ assigns an answer to each history. If all agree, we know the answer. If none fit, the record conflicts with the rules. If two disagree, we can ask what further evidence would distinguish them.

\clearpage
\subsection{Which Observations Must Survive?}

\unit{Keeping a conclusion intact}

Suppose the only thing keeping a rival alignment out is that it disagrees with two rows when we allow one error. Losing either row lets the rival in. Keeping just one will not do. For other rivals it may take several losses together. We call the list of all smallest combinations that would change the answer the \emph{loss kernel}. Smallest means that every row in the combination matters, not that all combinations have the same size.

Let $U$ be a finite set of observation names. A loss $L\subseteq U$ hides their readings, not their addresses. A missing physical cord that shifts addresses must instead be included in the histories. Start with the candidate histories satisfying the structural rules \emph{before} conditioning on the sheet. Each $h$ predicts one reading per row. Write $D_h$ for its disagreements with the sheet. For an allowance of $e$ errors the answer is
\begin{equation}
 A(L)=\{t(h): |D_h\setminus L|\le e\}.
\end{equation}
The target $t$ might be an entire alignment or the identity of a single cord. Another alignment can become possible without changing that cord's identity. We therefore count only histories that add a new answer. Since erasing a row relaxes a constraint, $A(L)$ can only grow. Write $\min_{\subseteq}$ for all inclusion-minimal members. Then
\begin{equation}
 K_t=\min_{\subseteq}
 \{D_h\setminus F:\ t(h)\notin A(\varnothing),\
                  F\subseteq D_h,\ |F|=e\}.
\end{equation}
Here $F$ lists the disagreements we can afford. All the remaining disagreements must disappear for this history to fit.

\result{Theorem 1}{preservation}To preserve the answer, keep at least one row from each set in $K_t$. This is necessary and sufficient: $A(L)\ne A(\varnothing)$ exactly when $L$ contains a member of $K_t$. Two records on the same names agree about whether the answer changes for every loss exactly when their kernels agree.

\begin{proof}
A new answer has some witness $h$ for which at most $e$ disagreements remain visible. Since $h$ initially had more than $e$, we can extend those visible disagreements to a set $F\subseteq D_h$ of size $e$. Then $D_h\setminus F\subseteq L$. Conversely, losing those disagreements admits $h$. Taking minimal sets leaves the test unchanged because $U$ is finite. To recover the kernel from the test, collect the minimal losses for which it says yes.\end{proof}

After a loss $E$ replace each $D\in K_t$ by $D\setminus E$ and minimize again. A subsequent loss $L$ contains a remainder exactly when $E\cup L$ contains an original member. Updates therefore commute relative to the original answer. An empty remainder records that it has already changed.

\unit{Why a disagreement can be indispensable}

In Santa Valley No.~1 a rival disagrees only at rows 4 and 23. One error is allowed. Either row disappearing is enough to admit this rival, so both must survive. Applying the same test to every rival leaves 46 minimal loss sets. A smallest set meeting them all is $\{2,4,8,14,23\}$ (Notes 10 and 11).

No member of the kernel contains another: it is an antichain. Its inclusion-minimal protecting panels form its blocker in the sense of \citet{blocker}. The question fixes which histories matter; the blocker calculation then finds what to retain. A canonical record need not be small: the antichain can be large.

\clearpage
\subsection{What Must Pass between Two Quipus?}

\unit{A record for the next reader}

Imagine two inventories. Both identify a cord as A. If row 1 fades, the first inventory allows A or B; the second allows A or C. In both cases, losing row 1 changes the answer. The two loss kernels are identical: $\{\{1\}\}$. Now a third inventory requires B. Only the first record can agree with it.

A record meant for reuse must therefore tell the next reader \emph{which} answers become possible. We keep a separate list of minimal losses for each possible answer.

For each possible boundary value $a$ and local error allowance $i$, let $P_Q(a,i,L)$ mean that some history of $Q$ with boundary $a$ is compatible after losing $L$. Require only that this predicate is increasing in $L$. Store
\begin{equation}
 \mathcal K_Q(a,i)=\min_{\subseteq}\{L\subseteq U:P_Q(a,i,L)\}.
\end{equation}
An external test specifies the answers it accepts. It passes if at least one accepted answer is possible. An empty family $\varnothing$ means the answer is impossible even after every loss; $\{\varnothing\}$ means the answer is possible already.

\result{Theorem 2}{composition and sufficiency}Suppose an external test may accept any subset of boundary values. Two records are interchangeable for every such test, loss and allowance if and only if their indexed families $\mathcal K$ agree. For two records $Q,R$, let $J(a,b,c)$ specify which boundary pairs may produce output $c$. If local errors are charged separately against a common budget $e$, the family for the joint output is
\begin{equation}
 \mathcal K_{J}(c,e)=\min_{\subseteq}
 \bigcup_{\substack{J(a,b,c)\\i+j\le e}}
   \{D\cup E:D\in\mathcal K_Q(a,i),\ E\in\mathcal K_R(b,j)\}.
\end{equation}

\begin{proof}
A boundary value is possible exactly when the losses contain one of its minimal sets, by finiteness and monotonicity. This answers every external test. Conversely the test accepting only $a$ reveals the predicate for $a$, hence its minimal sets. For joint feasibility one pair of values and one budget split must work simultaneously. The loss then contains a witness from each family, equivalently their union. Minimization gives the formula. The output is itself a record of the same kind, so the rule can be repeated.\end{proof}

\sub{Example}Suppose a disputed alignment of a first inventory is possible exactly when row 2 is lost. Its only compatible continuation in a second inventory is possible exactly when either row 2 or row 5 is lost. Row 2 denotes the same observation in both tests. With no errors, the combined losses are $\{2\}$ and $\{2,5\}$ before minimization. Only $\{2\}$ remains.

In the market of Figure~\ref{fig:market}, take the boundary to be the two possible answers to \emph{Does Leo reach Film?} Film needs to know which of its two contests to use, not why Art rejected Leo. A single bit suffices once Art has settled its choice. Before it does, Film must be ready for each answer still possible.

The theorem counts a shared loss once. A shared \emph{error} is different: if the same faulty source feeds both records, put the source state on the boundary and charge it once. When only some tests are allowed, a smaller record may suffice. The right boundary is determined by what the next reader can ask.

\clearpage
\section{Methods}

\unit{Choosing a panel before reading a sheet}

The mathematical chapter considers the evidence available after a sheet has been read. The earlier design problem is different. Let $h$ range over possible histories, $r_s(h)$ be the reading predicted at address $s$, and $t(h)$ be the answer sought. A fixed panel $S$ resolves the answer despite $e$ arbitrary substitutions precisely when
\[
  |\{s\in S:r_s(h)\ne r_s(h')\}|>2e
       \quad\text{whenever}\quad t(h)\ne t(h').
\]
If the test fails, two histories giving different answers can each explain the same report with at most $e$ errors. For faults affecting whole sources the relevant unit is a source's footprint (Note 1). The allowances specify deterministic tests; they are not estimated error rates.

\unit{Preserving a conclusion after reading a sheet}

For each excluded map, list its disagreements with the observed sheet. With one discrepancy allowed, hiding all but one of those rows admits the map. Collect every such loss set and discard duplicates and strict supersets. For the full map as target, this is the loss kernel of Theorem 1. A protecting panel must meet every member. Note 10 reports the four calculations. A trace of physical identity instead tests the remaining maps against one another (Note 11).

\unit{Sampling and measurement}

The six Santa Valley objects form a collection, not a random sample. We used the museum numbers to pair modern descriptions with the Archivo Radicati. The comparison uses ordinary primary pendants in investigator order. It excludes markers and top cords. Count one direct branch per subsidiary row attached to that parent, including a numbered row of zero length. A zero records no intervening subsidiary row in an intact run. Unknown entries remain unknown. We use the assigned addresses to check correspondence, not to infer how a historical reader began reading.

For $n$ pendants let $x_i$ be the modern count at zero-based index $i$. A possible transcription predicts $x_{(k+di)\bmod n}$ at sheet row $i$, with $0\le k<n$ and $d\in\{-1,1\}$. The target is whether $(k,d)=(0,1)$. We select the lexicographically first smallest panel giving at least three disagreements with every rival. We report one-based addresses. A panel is scored only for equal frames; an alternative is compatible if it differs from the observed panel at most once. We also checked minimality by testing all four-address sets for a rival agreeing on at least two entries. Rotations stress-test the correspondence. They do not imply that the physical support is circular.

\section{Evidence and Verification}

\unit{Sequence of tests}

Nos.~5 and 6 suggested features. The selection rule and predictions for Nos.~1--4 were saved locally before the individual-sheet comparison in this analysis. Prior access included collection metadata and No.~3's general description; its table was already cached. This was a within-project holdout, without public preregistration or a blinded human reader. Each comparison checks transfer between documents that can share an object, numbering conventions or earlier information. The ten addresses are neither ten independent artefacts nor an estimate of collection-wide accuracy. The one-deletion analysis on No.~1 followed the failed equal-frame check. Supplementary Notes 2, 3 and 9 give the document trail and Notes 10 and 11 the retrospective tests.

\unit{Reconstruction and design}

At Puruchuco we enumerated all increasing injections of the 58 body positions into 60, first imposing roles from another record and then requiring a single role per recurring literal code within the shorter record. We did not inspect knot amounts to choose between alignments. The seven-position result measures sufficiency after observing the pattern. It is not a prospective sampling rule. Supplementary Note 4 reports every lower-bound witness. Additional historical controls and a constructed writing experiment are in Supplementary Notes 5 and 6.

For the market design problem, a history comprises the receivers' strict rankings. A question compares two acceptable neighbours. Its cost is one and the answer persists. We minimize the largest number of questions across profiles for exact assignments at the specified dates. Supplementary Note 7 gives both the attaining policy and the lower bound.

\unit{Verification}

Python recomputes the panels and maps from catalogue and transcribed data. Lean checks the source-error and loss rules, the five-row and seven-position proofs conditional on their encoded inputs and the specified market theorems. The proofs do not authenticate observations or establish historical conventions. Supplementary Notes 8 and 10 specify the checks.

\unit{Research tools}

Google Gemini assisted in discussing the research design. OpenAI ChatGPT and Codex assisted with literature searches, reading Spanish-language archival scans, transcription, mathematical development, code, Lean proofs, figures and drafting. The analysis keeps transcriptions separate from predictions. Fresh AI readers saw the scans without the selected addresses. Recounting by row boundaries corrected reading errors and exposed an overlooked entry on No.~4. The later sheet checks use related witnesses. Neither step substitutes for independent human transcription or physical examination.

\section{Research Materials}

\unit{Data availability}

The structural queries use the \source{https://github.com/khipulab/open-khipu-repository/tree/4039ca51f4de661d80d0160596309c983a62a9c7}{Open Khipu Repository}, revision \texttt{4039ca51f4} (full identifier in Supplementary Note 8). The \source{https://khipus.up.edu.pe/archivo-radicati/ftr-001/}{Archivo Radicati, Universidad del Pac\'ifico}, hosts the individual records linked in the Supplementary Information. The \source{https://www.clevelandart.org/art/1940.469}{Cleveland Museum of Art} provides the photograph in Figure~\ref{fig:object} under CC0. Original scans remain with the source institutions. The prediction and transcription tables preserve the distinction between an observation, a proposed alignment and a conditional reconstruction.

\unit{Code availability}

The companion Lean repository, \texttt{neo-quipu}, contains the mathematics of the Neo Quipu. For the comparison in Figure~\ref{fig:splicing}, start with \texttt{Plates.lean}. For the two theorems, start with \texttt{Targets.lean} and \texttt{Interface.lean}. The repository also contains the conditional five-row and seven-position proofs. Note 8 distinguishes these results from the computations on the original records.

\unit{Acknowledgements and authorship}

I developed the Neo Quipu and its mathematical framework. The construction takes inspiration from Andean record keepers and draws on the work of community custodians, collections staff and scholars who have documented the surviving quipus. The matching example illustrates an application to limited-attention deferred acceptance, the subject of my separate paper with Dian Hong \citep{attention}.

\clearpage
\phantomsection\label{notes}
\pdfbookmark[1]{Supplementary notes: Evidence and proofs}{front}
\section*{Supplementary Notes: Evidence and Proofs}
\notehead{1}{When can two records be distinguished?}

A record represents a set of admissible histories, not a preferred completion. When $R$ and $S$ assign values to names in $X$ and $Y$, write $R\bowtie S$ for all joint assignments whose restrictions belong to the respective records. Let $\pi_D$ retain just the names in $D$. If $X\cap Y\subseteq B\subseteq X$ and $D\subseteq B\cup Y$, then
\[
 \pi_D(R\bowtie S)=\pi_D((\pi_B R)\bowtie S).
\]
Indeed each right-hand solution has a witness in $R$ agreeing on all names shared with $S$. The reverse follows by restriction. This is projection and join in the relational model \citep{codd}. For example, if $x=y$ in one record and $y=z$ in the next, retain $x$ and the shared name $y$ until the join. We can then discard $y$ and keep $x=z$. Dropping $y$ before the join may admit $x\ne z$. A cord's role in a later calculation determines whether it is safe to omit it.

\sub{Unreliable observations}Write $D(h,h')$ for the positions at which two predicted records differ. Allow wrong readings on any subset of an admissible fault set. Two histories give a common possible report exactly when
\[
                  D(h,h')\subseteq E\cup E'
\]
for some admissible faults $E,E'$. Necessity follows because outside the union both predictions must be true. For sufficiency, report the second prediction on $E$ and the first elsewhere. The report can disagree with the second only on $E'$. Restrict the test to pairs with unequal target answers. With $e$ arbitrary wrong coordinates in each history, the condition reduces to at most $2e$ differences. With faulty sources, use their whole footprints: a copied chart of 100 entries can fail through one source.

\sub{Exact anchors}Suppose all permutations of cord identities are allowed, each identity has a known feature vector and at most $e$ entries in the entire array can be wrong. Connect identities whose vectors differ in at most $e$ positions. A set of identities whose places are independently known guarantees full recovery precisely when it meets every edge. An uncovered edge permits a swap differing in at most $2e$ entries. Conversely any competing permutation moves at least two unanchored identities, each costing more than $e$ differences. Thus a smallest set of anchors is a minimum vertex cover. This is a different test from checking a particular order against its rotations.

\notehead{2}{Two ways to compare colour}

The archive links below use the Universidad del Pac\'ifico identifiers. Page numbers refer to the scans. The two objects in this note motivated the design applied to the four remaining objects. Colour along a cord, mixed colours within a span and the number of subsidiaries are different measurements.

\unit{No. 6: a missing entry, not a missing cord}

The 288 ordinary pendants of KH0323 (UR087) exclude five markers and thirteen top cords. In \ftr{040}, pp.~4--5, the groups with a longitudinal colour change are 1, 5, 6, 9, 10, 13, 17 and 18 out of 48 groups of six. Expanding the group labels gives 48 two-span positions. Modern data have 47 two-span positions, 240 single spans and one unrecorded colour. All observed span counts agree at the written placement, the only such placement out of 576.

The other five pendants in the modern cluster 73--78 have successive AB and YB spans. The missing colour belongs to database cord 3021432 at position 76. The group convention was known before the individual check. The individual entries in \ftr{038}, p.~6, and \ftr{039}, p.~9, show two sections, apparently darker then lighter brown, giving $10/(10+28)=0.263$ of the length before the transition. Treat the clean and corrected draft entries as one documentary tradition. They support two spans and an approximate fraction, not a literal equivalence of colour codes or an absolute length. The modern length is 31~cm.

\unit{No. 5: changing the measured property}

KH0325 (UR089) has 204 ordinary pendants and two markers, after positions 72 and 138. One span per pendant makes all 408 orientations indistinguishable. For the second colour test, we coarsened catalogue mixtures to a binary label and expanded the series in \ftr{025}, pp.~2--3, and \ftr{022}, pp.~1--2. There are 33 series; the eighteenth covers 103--114. Both charts label 186 as mixed, as does \ftr{019}, p.~12. The three preselected positions therefore give single, single, mixed instead of three singles.

\begin{evidencetable}{Colour and Branch Counts on Santa Valley No.~5}
\begin{tabular}{@{}lrrrr@{}}\toprule
Feature on No.~5 & Agreement & Constant rule & Errors & Next best errors\\\midrule
Single or mixed & 179/204 & 138/204 & 25 & 33\\
Direct branches & 200/204 & 140/204 & 4 & 52\\\bottomrule
\end{tabular}
\end{evidencetable}
The constant rules predict mixed and zero, respectively. The last column gives the smallest error count at a different placement. For the branch counts in \ftr{025}, pp.~8--9, three sections list 28, 8 and 28 parents, with 38, 8 and 38 children. The modern record has 62 parents and 82 children. The minimum distance between two modern placements is 54 for branches but only 16 for binary colour. The respective substitution guarantees are 26 and 7 errors. Twenty-five colour disagreements exceed the guarantee even though the full sequence still selects the written order.

\notehead{3}{Which five positions should we inspect?}

We compare only direct branches. A handwritten zero means no intervening subsidiary in an intact run. A positive count can include a trace. The No.~5 discrepancies illustrate the distinction: \ftr{021}, pp.~1 and 9, contains indications of earlier attachments at 14 and 190. Its p.~4 and \ftr{019}, pp.~4--5, place a branch at 55 rather than at 56 as in the summary. A photograph resolving the two adjacent parent knots would distinguish the assignments. It need not adjudicate the other two cases.

\unit{Prediction and check on Nos. 1--4}
\begin{evidencetable}{Selected Positions and Branch Counts in the Modern Inventories}
\begin{tabular}{@{}llrlrl@{}}\toprule
No. & Catalogue & $n$ & Modern positions & Counts & Archive and pages\\\midrule
1 & KH0324 &54&1, 17, 26, 28, 45&0, 2, 3, 1, 3&\ftr{002} 1, 2, 3, 3, 5\\
2 & KH0327 &90&2, 3, 20, 32, 33&1, 2, 1, 2, 3&\ftr{007} 1, 1, 2, 3, 3\\
3 & KH0326 &108&2, 9, 27, 48, 89&0, 2, 2, 1, 1&\ftr{011} 1, 1, 2, 3, 5\\
4 & KH0328 &60&None&---&\ftr{015}\\\bottomrule
\end{tabular}
\end{evidencetable}

For Nos.~2 and 3 the archive readings equal the five predicted counts in order. For No.~1 the same row numbers give $0,0,1,1,2$ but the table stops at 53. It is excluded from equal-frame scoring, not realigned to earn a success. On No.~4 a reflection fixes the sole modern parent with branches, number 2. The earlier sheet records an additional trace (Note 9). The full sequences' distances to their closest rivals are 20, 22, 22 and 0, respectively.

\sub{How much does selection matter?}For each five-set a rival compromises the one-error guarantee if and only if it agrees on some triple. We counted all sets avoiding such triples twice: by intersecting allowed extensions of pairs and by tracking which rivals had already agreed once and twice. The latter rejects a subset as soon as any rival agrees a third time. The totals agree.
\begin{evidencetable}{Five-Position Panels That Identify the Written Order}
\begin{tabular}{@{}lrrr@{}}\toprule
No. & All five-sets & Guarantee written order & Fraction (\%)\\\midrule
1 & 3,162,510 & 596 & 0.018846\\
2 & 43,949,268 & 609 & 0.001386\\
3 & 111,469,176 & 817 & 0.000733\\
4 & 5,461,512 & 0 & 0\\\bottomrule
\end{tabular}
\end{evidencetable}
These are retrospective modern-only design calculations. They price the guarantee against a substitution, not mere success in the absence of error.

\sub{No. 1, after the frame discrepancy}The 53 transcribed parent rows give 49 children on 28 parents, matching \ftr{001}, p.~2. Deleting each modern position in turn gives four minima, all disagreeing only at handwritten row 23. Page 1 places the short series second. Of the four modern lengths at 5--8 (38, 35.5, 42.5 and 0~cm), only the last has termination code B, broken. A different group boundary or evidence that the earlier list already counted that stub would undermine this explanation.

\notehead{4}{Why seven and not six?}

\unit{Two models on UR064 and UR068}

Retain the first 13 positions and suppose the next 58 surviving positions map increasingly into 60 reference positions. For skipped boundaries $13\le a\le b\le71$, the shorter record's cord $i$ maps to $i+{\bf1}_{a<i}+{\bf1}_{b<i}$, with gaps $a+1,b+2$. There are $\binom{60}{2}$ placements. Require each code to occupy one of its observed residues modulo four on UR068. Three placements survive:
\begin{evidencetable}{Three Alignments of the Puruchuco Accounts}
\begin{tabular}{@{}lrr@{}}\toprule
Reference gaps & Image of cord 58 & Image of cord 59\\\midrule
37, 59 &60&61\\
37, 60 &59&61\\
37, 61 &59&60\\\bottomrule
\end{tabular}
\end{evidencetable}
These are the only variable images. Both correspondences are necessary for a fixed test distinguishing all three maps; in a sequential test, the second column of images alone can sometimes decide the matter.

\unit{A rule using only the shorter body's codes}

Now require a single residue for each recurring literal code on UR064. The four equal-code spans $[34,37)$, $[36,43)$, $[37,60)$ and $[59,66)$ have lengths 3, 7, 23 and 7. Each must contain exactly one skipped boundary to make the completed distance divisible by four. The first and last are disjoint, so intersecting the first two forces $a=36$, and intersecting the last two forces $b=59$. All 58 observed colours are consistent there.

The following seven disjoint sets must each contribute at least one observation. Withholding an entire row leaves the indicated rival admissible even while all observations outside the row are known. This proves the lower bound; Figure~\ref{fig:gaps} uses one observation per row.
\begin{evidencetable}{Rival Alignments under Withheld Observations}
\begin{tabular}{@{}lr@{}}\toprule
Withheld observations & Rival gaps\\\midrule
36 alone &36, 61\\
37 alone &38, 61\\
59 alone &37, 60\\
60 alone &37, 62\\
Every GG except 36 &36, 61\\
Every GG:AB:W except 59 &37, 60\\
Every W except 37 and 60 &38, 62\\\bottomrule
\end{tabular}
\end{evidencetable}

\sub{Controls}Masking one position on UR068 locates 54 of 60 uniquely. Masking two locates 1,435 of 1,770 pairs uniquely. All ties retain the known answer by construction: the intact codes already satisfy the rule. Using instead a dictionary learned from two other twenty-position sections and giving the section endpoints locates 56 of 60 single and 504 of 570 double masks. Different supplied information explains the different denominators.

\notehead{5}{Arithmetic, correspondence and affiliation}

\unit{What exactly is the missing quantity?}

The \source{https://www.khipufieldguide.com/notebook/fieldmarks/subsidiary_pendant_sum/html/KT005.html}{KT005 sum table} supplies two numerical fits to the twelve in Figure~\ref{fig:object}. Group 6, positions 3, 4 and 6 give $2+1+9$. Group 1, position 1 and group 2, positions 2 and 3 give $10+1+1$. Those units are at different addresses. See also \source{https://www.khipufieldguide.com/catalog/KT005.html}{Thompson's object record}.

\sub{A near balance}For \source{https://courses.cit.cornell.edu/quipu/data/as120.pdf}{Ascher and Ascher, AS120}, fix the first three groups of eight and vary the order of the fourth. Seven of eight component sums equal the first group. The miss is $641+808+448=1{,}897$ against $1{,}896$. No candidate fourth-group entry fits this slot. Each other slot forces its recorded cord, so only one of $8!$ orders fits seven. We reproduce a published relation and test how much order it determines.

\sub{An exact balance with a local discrepancy}For \source{https://courses.cit.cornell.edu/quipu/data/as49.pdf}{AS49, pp.~273--278}, group pendants 2--37 into six rows of six. The column sums are $(5,4,6,7,7,3)$; pendants 50--55 give $(5,4,6,8,10,4)$. Three positions agree under this reading of the printed table, rather than four as described in the summary. Yet pendants 50--55 and 56--61 each sum to 37. If only losses in the earlier groups explain the discrepancy, five units are missing. That hypothesis does not tell us how many cords were lost.

\unit{Which other account should we consult?}

At Inkawasi \citep{inkawasi}, among 125 complete positive three-cord groups, the first is the sum of the others in 68 and their absolute difference in three. Among 190 pairs of objects, the two published numerical links rank first and second by distinct shared triples, with six and five. One more pair shares one; the other 187 share none. On 53 masked triples, searching the physically tied partner for the two visible values returns no candidate. The numerical partner supplies 27 candidates, 22 correct. These are controls using known links, not newly identified transactions.

For the documented pair UR066 and UR067 at Puruchuco, permuting five four-cord blocks gives 120 candidates. Matching ordered colours alone leaves 72 minimizers and excludes the written order. Four distinct positive white-cord values (19, 22, 156 and 2,904) uniquely pair four blocks. Bijection supplies the fifth. Of 15 nonwhite slots, ten have scorable paired readings and all ten agree. Five remain unscored. This rule was developed on this pair. No amounts on UR064 or UR068 enter that check.

\unit{Affiliation from a named board}

At Mangas \citep{mangas}, a published end-knot rule agrees with reported affiliation for 15 intact examples in ten surname groups. A sixteenth lacks the end. Substituting a surviving knot gives a conflict. We leave that case unresolved.

\notehead{6}{What can a letter tell us?}

\sub{A conditional social relation}The Santa Valley census interpretation in the literature \citep{medrano,fitz} proposes a correspondence with 130 named taxpayers. Treat Guauyan (41), Ucore (32), Corongo (23), Namus (18), Cuyuchin (9) and Cusca (7) as indivisible. Of 62 assignments to two nonempty labelled halves, five give $|70-v|+|63-(130-v)|\le5$, with $v$ the assigned verso total and 70, 63 the observed first-attachment counts.
\begin{evidencetable}{Assignments to the Verso Half and Their Discrepancies}
\begin{tabular}{@{}lrr@{}}\toprule
Assigned to verso & $v$ & Discrepancy\\\midrule
Guauyan, Namus, Cuyuchin &68&3\\
Guauyan, Corongo, Cusca &71&5\\
Guauyan, Namus, Cusca &66&5\\
Ucore, Corongo, Cuyuchin, Cusca &71&5\\
Ucore, Namus, Cuyuchin, Cusca &66&5\\\bottomrule
\end{tabular}
\end{evidencetable}
Guauyan and Ucore are always apart, as are Corongo and Namus. Whether Guauyan and Namus belong together varies. A separate account of their affiliation would exclude some rows. The table is conditional on the documentary link, tolerance and intact communities.

\sub{Two letters at Collata}In \citeauthor{collata}'s account (\citeyear{collata}), community testimony identifies Alluka with letter A. The last three recorded signs on A are dark-brown guanaco, wrapped mixed, blue llama. On B they are dark-brown guanaco, blue llama, golden-brown vicu\~na. Under the proposed sound values on A, the middle is \emph{llu} and the last \emph{ka}. If sounds transfer and a lineage uses the same middle sound, the second letter's middle sign excludes that same signature. Relax either restriction and the evidence no longer settles shared authorship. The sign alone cannot tell us who sent B or what its bearer was asked to do. We rely on published descriptions; decisions on access to sacred records belong with their custodians.

\sub{A control with a key}For a Taketomi teaching model in the \source{https://www.lib.u-ryukyu.ac.jp/lib_uploadfile/publication/biblio73.pdf}{University of the Ryukyus Library bulletin, pp.~4--7}, the documented total and four labour counts imply $39-(7+10+8+10)=4$. Hide the first count too: only their sum, eleven, is known. Ten positive ordered splits remain. The control supplies no Andean sound values.

\sub{Writing a record whose key we choose}We encoded \emph{Chichi munqui / Riti munqui} from \source{https://www.memoriachilena.gob.cl/602/w3-article-8650.html}{Garcilaso, \emph{Comentarios reales}, II.27 (1609)}, a verse about hail and snow. This is a modern construction. For four word columns $c_i$ over $\mathbb F_{67}$, add $P=\sum c_i$ and $Q=\sum i c_i$. With known addresses any two erasures are recoverable: two missing data columns have determinant $j-i\ne0$; a remaining check handles one. With one missing address, $P$ still gives its contents $x$. Moving $x$ across a block $B$ preserves $Q$ exactly when $\sum_{c\in B}c=|B|x$. Thus even an engineered code can preserve the words but lose their places.

\notehead{7}{Designing for a second settlement}

\unit{The chain}

Let $L\ge1$ receivers have one place each. At receiver $i$ the potential proposers are an incoming applicant, a local applicant and a third applicant who applies only there. The first incoming applicant applies only to receiver 1. The local applicant ranks $i$ first, then $i+1$ if it exists, and is thus the next receiver's incoming applicant. Neighbours are acceptable and all other pairs are ineligible. All combinations of strict receiver rankings are possible. The only contemplated shock removes the first incoming applicant.

\sub{What travels down the chain}At the first place every available candidate prefers it to any alternative. Its favourite must win or that pair would block. At each subsequent place the previous local applicant is available precisely if rejected upstream. Among these available neighbours the favourite must win by the same reasoning. Induction forces the entire stable assignment, hence proposer deferred acceptance. One bit passes between adjacent places. The names attached to that bit come from the public eligibility graph.

\sub{Two answers per place suffice}Compare Local with Third, then compare their winner with Incoming. The first answer settles the contest without Incoming and the second settles it with Incoming. The receiver may compare potential neighbours in advance even if they never apply. Only truthful binary comparisons cost attention. Execution rights continue independently of visibility. The platform may interleave receivers and adapt its next question.

\sub{Two answers per place are necessary}Give every receiver the ranking Incoming above Local above Third. Every incoming applicant arrives on the first date. At any one receiver a single comparison, regardless of which pair was chosen, leaves at least two possible winners. Changing the order only there can change its winner without altering any recorded answer or upstream outcome. This argument holds simultaneously at all receivers along the same path. Thus even an adaptive tree needs $2L$ answers in the worst case. The fallback-first policy is itself optimal today. Its saving relative to asking the incumbent first is not a strict gain over every first-date optimum.

\unit{When the next departure is unknown}

Let A, B and C compete for one place. If A alone can leave, comparing B and C first suffices with a second question about A. If A or B may leave and the record must be ready before learning which, there are five distinct answers for (today, without A, without B):
\[
 (A,B,A),\ (A,C,A),\ (B,B,A),\ (B,B,C),\ (C,C,C).
\]
A binary tree of depth two has at most four leaves. Three questions suffice to rank all three. This count concerns settlement without callbacks. A separate finite Lean proof also checks the worst-case bound when questions about survivors are allowed after learning the departure.

\notehead{8}{What the replication checks}

\unit{Larger markets and repeated decisions}

\sub{A smaller family of tests}Suppose $n$ applicants seek a common place, then a private fallback where each competes with a single resident. Residents apply nowhere else. Fix one completion of the record. For each of its first $k+1$ names, delete exactly the applicants above that name at the common place. If at most $k<n$ applicants may leave, agreement of all completions on these tests is equivalent to agreement after every allowed withdrawal.

To see why, take a roster won by $x$ under the chosen completion. The test for $x$ restores all absent names below $x$. A rival ranking that still awards $x$ the place in this larger contest must also do so in the smaller one. Each contested private place on the smaller roster already faced that contest on the larger one. For $n=16$, $k=2$, the record need only pass three roster tests rather than $1+16+\binom{16}{2}=137$. These are computational tests, not questions to participants.

\unit{What the mathematical checks cover}

In the companion Lean repository, \texttt{hide\_exact} verifies that hiding a name preserves the comparisons between surviving names (Proposition 1). For Theorem 1, \texttt{loss\_formula} derives the kernel for any target, \texttt{preservation} proves the change test, and \texttt{keep} characterizes the rows that suffice. In particular, a new reconstruction matters only if it adds a new answer.

For Theorem 2, \texttt{all\_tests} characterizes which records answer every boundary test identically. The proof \texttt{union\_formula} checks the displayed composition rule, including the split of the error allowance. Whether the two records have separately chargeable errors is a question about their sources.

\unit{Verification boundaries}

The Open Khipu Repository revision is \texttt{4039ca51f4de661d80d0160596309c983a62a9c7}. The prediction file and scan hashes fix the computational inputs. Separate Python checks score the tables, enumerate inspection panels and replay masked positions. Additional Lean checks cover the arithmetic, community and letter examples and the matching application. No formal calculation can authenticate a transcription.

\notehead{9}{What survived in the margins}

\unit{Four complete tables}

Count a numbered A row in the interval after each Col.\ row and before the next, regardless of the value in the length or position field. The first pass on No.~4 missed an interlinear A.1 between 34 and 35 on \ftr{015}, p.~2. Its two fields read 00. Including it corrects the sheet transcription, without changing the catalogue or the original prediction of non-identification. Under this rule all four tables give one more subsidiary than the aligned modern inventory.

\begin{evidencetable}{Subsidiary Counts in the Paired Inventories}
\begin{tabular}{@{}lrrrll@{}}\toprule
No. & Agree/rows & Counts$^*$ & Parent & Companion & Description\\\midrule
1 &52/53 &49/48&23&\ftr{005}, p.~3&Trace only\\
2 &89/90 &36/35&46&\ftr{009}, p.~3&Mark only\\
3 &107/108 &24/23&3&\ftr{013}, p.~1&Second branch, broken at 2.5~cm\\
4 &59/60 &2/1&34&\ftr{017}, p.~2&Trace only\\\bottomrule
\end{tabular}
\end{evidencetable}
{\small $^*$Subsidiary counts, earlier/modern. Parent numbers use the sheet frame. All four tied omissions on No.~1 give the same aligned sequence. Its residual at 23 concerns a subsidiary, not the disputed primary at 8.}

Radicati himself argued from the grouping that no pendants were missing from the six objects (\source{https://sisbib.unmsm.edu.pe/BibVirtual/libros/2008/estud_quipu/contenido.htm}{\emph{Estudios sobre los quipus}, 2006, pp.~159--160}). The two counts on No.~1 could differ over what to include. Neither \ftr{004} nor \ftr{005} independently locates a missing primary.

We saw the descriptions for Nos.~1 and 4 before recording a prediction that a mark would be mentioned at 46 on No.~2. The words \emph{solo queda la se\~nal} begin on the subsidiary line below 46. The preceding note starts below 45 and crosses a rule. A fresh AI reading initially displaced the note by one row; a full-width crop resolved its alignment. On No.~3 the second subsidiary is a short remnant. We retained it. Dropping all zero-length entries would also erase rows where the two inventories agree.

\unit{Three length measurements resolve the No. 4 reflection}

The single modern branching pendant can correspond to 2 or 34 in either direction with one count discrepancy. On the modern lengths we chose the three sites with greatest minimum contrast to the written order, excluding 19--43 because that page's lengths had just been inspected. The test tolerance was 2~cm with one arbitrary outlier. Sites and tolerance were saved locally before reading the companion table.
\begin{evidencetable}{Santa Valley No.~4: Lengths under Alternative Alignments}
\begin{tabular}{@{}lrrrr@{}}\toprule
Placement or source & 6 & 4 & 10 & Second-smallest error (cm)\\\midrule
\ftr{017}, p.~1, corrected numbering &51&50&47.5&---\\
2, forward (written)&53&51&49&1.5\\
2, reflected &35.5&38.5&38&11.5\\
34, forward &38.5&37&35&12.5\\
34, reflected &39&37&35&12.5\\\bottomrule
\end{tabular}
\end{evidencetable}
Every contrast between the written order and a rival exceeds 4~cm at all three sites. Any two sets of two reliable readings overlap, so they cannot support opposite answers. With just two sites, taking one exact reading from each placement defeats the guarantee. Lean checks both claims. For this particular report the written order alone fits for tolerances from 1.5 to strictly below 11.5~cm. This is a documentary correspondence, not evidence of the historical direction of reading.

\notehead{10}{The smallest losses that change an answer}

\unit{From a reading to a reusable mathematical object}

Fix a finite set of named rows $U$, an observed report and a family of maps $h$. Let $D_h$ be the rows where the map and report disagree. If rows $L$ become unreadable, the maps still compatible with at most $e$ discrepancies are
\[
 \mathcal H(L)=\{h:|D_h\setminus L|\le e\}.
\]
Losing a reading here preserves the row's address. An omitted pendant changes addresses and is part of $h$ itself. We keep the original set $\mathcal H(\varnothing)$ and form the \emph{loss kernel}
\[
 K=\min_{\subseteq}\{D_h\setminus F:\ |D_h|>e,\ F\subseteq D_h,\ |F|=e\},
\]
where the minimum retains \emph{all} inclusion-minimal sets, not just those with fewest rows. This is a derived record for a particular question: has the original set of maps changed?

\sub{Reading}The answer changes exactly when $L$ contains a member of $K$. A previously excluded map returns precisely when all but at most $e$ of its disagreements disappear. Existing maps cannot be lost. Equivalently, the retained rows must meet every member of $K$ to keep the original answer.

\sub{Minimality}Two records answer this question identically for every loss set if and only if their kernels agree. Indeed the kernel is recoverable from the yes answers by taking their minimal members. Any summary that preserves all these decisions must distinguish different kernels. This need not be a small list. It does not identify the returning map or replace the source observations.

\sub{Composition}After the loss of $E$, replace $K$ by the minimal members of $\{B\setminus E:B\in K\}$. A later loss $F$ contains one such remainder exactly when $E\cup F$ contained a member of $K$. Updating in either order therefore gives the same record. An empty member means that the original answer has already changed. To study losses relative to a \emph{new} answer, recompute from the evidence.

\unit{Four retrospective calculations}
\begin{evidencetable}{Smallest Panels Preserving the Surviving Alignments}
\begin{tabular}{@{}lrrrrrr@{}}\toprule
No. & Maps & Survive & Fixed rows & $|K|$ & Fewest rows & Such panels\\\midrule
1 &5,724&4&50/53&46&5&45\\
2 &180&1&90/90&7,035&3&5\\
3 &216&1&108/108&6,755&3&2\\
4 &120&4&0/60&117&2&1\\\bottomrule
\end{tabular}
\end{evidencetable}
All use one discrepancy and the complete parent counts of Note 9. A fixed row maps to one catalogue pendant across all survivors. For No.~1 omit one of 54 pendants, then use every start and both directions. For Nos.~2--4 use equal lengths. On No.~4 the two rows preserve ambiguity, not a unique alignment. Lengths are excluded here.

On Nos.~2 and 3 three rows suffice \emph{given the observed answers}. Five were necessary for the earlier guarantee \emph{before} any answers, because two possible maps could each explain one error (Note 1). These calculations condition on the same source material; they are not four new tests.

\notehead{11}{How to tell the four omissions apart}

\unit{A five-row certificate for the comparison}

Radicati's \ftr{002} has 53 parent rows; the modern record KH0324 has 54 ordinary pendants. We used both enumerations: omit a catalogue entry and rotate the remaining sequence, or walk the intact catalogue from a surviving entry and skip one of the other 53. Both directions are allowed. The two calculations agree on all four surviving maps and the 46 minimal losses. We retained the discrepancy at row 23 even though the companion document describes a trace.

The singleton losses are rows 4, 8 and 23. Any panel preserving the four maps must include them. Four other minimal losses have empty common intersection, so one additional row never suffices. Two do: rows 2 and 14 meet every loss not already met. Another enumeration tests the three mandatory rows with each of zero, one or two further rows against the original maps. It finds 0, 0 and 45 successful panels respectively.

\unit{A different observation for a different question}

The five readings preserve the alternatives. To choose among them, consider an independent tracing that reliably identifies the catalogue pendant corresponding to a written row. For the four maps, the trace would give the following answers. These are predictions conditional on the maps, not observed identities.

\begin{evidencetable}{Predicted Cord Identities under Each Omission}
\begin{tabular}{@{}lcccc@{}}\toprule
&\multicolumn{4}{c}{Omitted catalogue pendant}\\\cmidrule(lr){2-5}
Written row&5&6&7&8\\\midrule
5&6&5&5&5\\
6&7&7&6&6\\
7&8&8&8&7\\\bottomrule
\end{tabular}
\end{evidencetable}

Begin at row 6. A link to pendant 7 leaves omissions 5 and 6: trace row 5. A link to pendant 6 leaves omissions 7 and 8: trace row 7. Any answer outside the row's two values contradicts all four maps. A reader who must order all traces in advance needs all three. Each adjacent pair of columns differs on just one row.

\sub{Any length of run}Suppose the order and start have been established and one omitted address $g$ lies in a run of $k$ consecutive possibilities. Written row $r$ maps to catalogue position $r+1$ if $g\le r$, and to $r$ otherwise. Each trace therefore supplies at most one bit. Every internal boundary is necessary for a fixed plan, since only the query at that boundary separates the adjacent omissions. All $k-1$ suffice. A plan with at most $b$ successive traces works exactly when $k\le 2^b$: each response splits the interval in two, and a midpoint query always leaves at most $\lceil k/2\rceil$ possibilities. This is binary search on the uncertainty left by the material record.

\sub{Verification}Python derives the kernel from the transcriptions, checks its 46 masks against the Lean input and counts panels. Lean verifies the general loss rules, the size-five certificate conditional on those masks, and the fixed and adaptive bounds under the tracing model. No new physical trace was used. A disagreement with the proposed correspondence would call for revisiting the frame, the error allowance or the transcription.

\Needspace{10\baselineskip}
\pdfbookmark[1]{References}{bib}
\begingroup
\small
\setlength{\bibsep}{2pt plus .4pt}

\endgroup

\end{document}